\documentclass[10pt,conference]{IEEEtran}
\IEEEoverridecommandlockouts
\usepackage{cite}
\usepackage{amsmath,amssymb,amsfonts}
\usepackage{algorithm}
\usepackage{graphicx}
\usepackage{textcomp}
\usepackage{subcaption}
\usepackage{xcolor}
\usepackage{xspace}
\usepackage{booktabs}
\usepackage{svg}
\usepackage{siunitx}
\usepackage[noend]{algpseudocode}
\usepackage{braket}
\usepackage[hidelinks]{hyperref}
\usepackage{svg}
\usepackage{tikz}

\newcommand{\receta}{ReCeTa\xspace}

\def\BibTeX{{\rm B\kern-.05em{\sc i\kern-.025em b}\kern-.08em 
    T\kern-.1667em\lower.7ex\hbox{E}\kern-.125emX}}

\begin{document}

\title{Scaling the Resource-Centric, Task-based (\receta) Framework for Quantum Network Control}

\author{
 \IEEEauthorblockN{Alexander Pirker\IEEEauthorrefmark{5}\IEEEauthorrefmark{1},
 Belen Muñoz\IEEEauthorrefmark{1},
 Igor Kadota\IEEEauthorrefmark{4}, \\
 Robert J. Hayek\IEEEauthorrefmark{2}\IEEEauthorrefmark{4}, 
 Alexander Kolar\IEEEauthorrefmark{2}\IEEEauthorrefmark{3},
 Joaquin Chung\IEEEauthorrefmark{2}, 
 Rajkumar Kettimuthu\IEEEauthorrefmark{2}
 }
  \IEEEauthorblockA{
     \IEEEauthorrefmark{5}
     Institut für Theoretische Physik, Universität Innsbruck, Innsbruck, Austria \\
     Email: alexander.pirker@uibk.ac.at \\
 }
 \IEEEauthorblockA{
     \IEEEauthorrefmark{1}
     Quantum Network Design GmbH, Innsbruck, Austria \\
     Email: \{alexander.pirker, belen.munoz\}@qnetworkdesign.com \\
 }
 \IEEEauthorblockA{
     \IEEEauthorrefmark{2}
     Data Science and Learning, Argonne National Laboratory, Lemont, USA \\
     Email: \{rhayek, akolar, chungmiranda, kettimut\}@anl.gov \\
 }
 \IEEEauthorblockA{
     \IEEEauthorrefmark{3}
     Pritzker School of Molecular Engineering, University of Chicago, Chicago, USA \\
     Email: atkolar@uchicago.edu
 }
 \IEEEauthorblockA{
     \IEEEauthorrefmark{4}
     Department of Electrical and Computer Engineering, Northwestern University, Evanston, USA \\
     Email: kadota@northwestern.edu \\
 }
}

\maketitle

\begin{abstract}
Layered network architectures are a powerful abstraction to organize the functionalities of classical networks. With the advent of quantum networks, researchers and engineers applied such a hierarchical approach to the quantum realm. However, the service provided by quantum networks may require an alternative approach. The resource-centric, task-based (\receta) framework for quantum network control puts resources and tasks at its core operational principles. It breaks hierarchies by organizing network functions into task compositions. Scaling it poses a significant challenge, as workflow derivations correspond to optimization problems. Moreover, the tracking of network resources remains challenging. We propose schemes to overcome these problems. First, we introduce transient resources. Second, we leverage network segmentation for saga derivation. We propose two protocols, one requiring global knowledge of the segment-connectivity and one requiring local knowledge with sequential planning. We present a complexity analysis and a numerical simulation of our proposals, finding optimal values for segment sizes.   
\end{abstract}


\section{Introduction}\label{sec:introduction}
Quantum networks hold the promise to enable applications beyond classical means. Some of these applications, such as quantum key distribution~\cite{RennerPhd,LoQKD,ZhaoQKD,GottesmanQKD}, have not only been proven to supersede classical systems, but they have also already been deployed in real-world critical infrastructure. This demonstrates that quantum networks, even though in an infant state from a commercial perspective, will form an important pillar for future networks and society. More advanced applications, such as distributed quantum computing~\cite{Beals20120686,CiracDistributed,CALEFFI2024110672,Cacciapuoti18,Caleffi18a} and quantum sensing~\cite{Eldredge16,Sekatski2020,Hamann_2024,Hamann_2025}, promise to overcome the computational limitations of classical systems.

Quantum networks serve a fundamentally different purpose than classical networks. The sole purpose of a classical packet network is to send bits between endpoints. In contrast, quantum network devices may share entanglement, which is a correlation characteristic unique to quantum mechanics. To distribute entanglement, devices need to send qubits across a physical medium. Unlike classical information, quantum information cannot be cloned in full generality~\cite{NoCloning}, and the distance of directly sending qubits is limited~\cite{Pirandola2017}. To overcome these two fundamental problems, quantum repeater protocols were developed~\cite{1GRepeater,Jiang2009,DurRepeater,Azuma2015,VanMeter2014book,Mantri2025,2bp8-cdxc}, enabling long-distance quantum communication/entanglement. However, these are not the only issues one must address when building a quantum network. 

Currently, several proposals have been introduced to organize the responsibilities in quantum networks. Early proposals followed a hierarchical approach, inspired by the famous OSI model~\cite{Zimmermann88}. This resulted in numerous quantum network stack models~\cite{VanMeterStack1,VanMeterQRNA,WehnerStack1,WehnerStack2,WehnerStack3,Pirker_2019}. However, this approach has limitations due to the strict asynchronous operations required by quantum networks. Therefore, recent works deviate from the layered abstraction and take inspiration from Software-Defined Networking (SDN) with the plane model for quantum networks~\cite{hayek_review_2026}. 

The plane abstraction models the networks using a three-plane abstraction, commonly consisting of control, logical, and infrastructure. This model is commonly implemented on recent quantum networking testbeds~\cite{quantnet-qce25, amlou_measurement_2026, hayek_software_2026}. As a result, recent works explore building control suites into the control plane that focus on task-based workflow pipelines. The first work in this direction was~\cite{Pirker2025}. Subsequently, ~\cite{cacciapuoti2026quantuminternetprotocolsuite} proposed a shift towards actions in workflows instead of layering. However, this work proposes a full quantum in-band implementation of a control plane instead of a decoupled classical control plane.

The work of~\cite{Pirker2025} introduced a resource-centric, task-based (\receta) framework for quantum network control. The authors identify that networks should organize their network functions around resources, such as channels, entanglement, and classical messaging. The \receta framework augments these resources with tasks that use them. Moreover, tasks can create new resources as a result of their execution. Tasks form the elementary building blocks to execute workflows.

The \receta framework forms larger protocols by combining tasks into workflows. In this context, applications demand objectives that describe what the control plane should do, without explicitly describing how. For example, an application objective may demand the generation of a GHZ state of a certain fidelity between three nodes in a network. The control plane of the network is responsible for composing a concrete workflow, referred to as saga, from elementary tasks. These tasks use the available resources of the network to achieve the objective. We observe that such a saga derivation can be formulated in terms of an optimization problem. The control plane's responsibility is to optimize the resources and available tasks of the network to achieve the objective. 

The \receta framework was recently simulated in \cite{pirker2026centralizingtaskbasedapproachquantum} using a centralized control plane implementation. It was demonstrated that the framework is highly performant in high-load scenarios. However, both \cite{Pirker2025} and \cite{pirker2026centralizingtaskbasedapproachquantum}, do not address one fundamental question of the \receta framework: \emph{How to scale the framework to large networks?}
It is easy to see that the control plane of a quantum network with several thousand nodes, sharing potentially thousands of entangled states, may not be able to derive sagas in a computationally efficient manner. Here we tackle this scaling problem of the \receta framework by introducing two concepts: transient resources and network segmentation with virtual resources. 

The first concept is transient resources. In the original study the authors identified entanglement as one of the key resources in a quantum network~\cite{Pirker2025}. The paper outlined that all resources in a network must be tracked. Here we relax this strict requirement and instead only track the output resources of sagas. The motivation of this approach originates from entanglement-based quantum networks \cite{Cuquet2012,Pirker_2018,Pirker_2019,Meignant_2019}, in which the nodes of a network maintain an entangled state shared between the nodes of the network. This state is often referred to as a network state in the literature. The nodes consume the network state on incoming requests from applications with the aim to minimize the time-to-serve. By transferring this concept into the \receta framework for quantum network control, we find that when generating an entanglement resource, only the entangled output state of a saga matters to the network nodes. We rigorously discuss transient resources in Section~\ref{sec:scalability:transient}.

The second concept we introduce corresponds to network segmentation and virtual resources for saga derivation. To tackle the scalability problem of handling thousands of nodes and entangled states in a quantum network, and the resulting computational complexity emerging from an overwhelming number of nodes and resources, we divide a network into smaller units, referred to as segments. These segments have their own control plane instance that derives sagas for their respective segment individually. Segments connect with each other via resources. To derive sagas spanning several segments we propose two protocols, namely the graph-based saga-derivation (see Section~\ref{sec:scalability:segmentation:graph}) and the gateway-based saga-derivation (see Section~\ref{sec:scalability:segmentation:gateway}). The key concept is to introduce virtual resources in sagas, allowing to delegate saga derivation to control planes of other segments without knowing the internals of these segments. We consequently analyze both of these approaches with regards to their scaling, in terms of memory, runtime and classical messaging by varying the number of clients/nodes within a single segment and the connectivity between segments. 

The rest of paper proceeds as follows. We provide the necessary background information and prior research in Section~\ref{sec:background}, and presents the concepts to scale the \receta framework, including the problem setting studied in this paper in Section~\ref{sec:scalability}. We present a complexity analysis of the proposed protocols in Section~\ref{sec:complexity-analysis}. The results and findings are discussed in Section~\ref{sec:results}. We present our conclusions in Section~\ref{sec:conclusions}.

\section{Results}

\subsection{Background}\label{sec:background}
This section provides the necessary background to understand why the \receta framework deviates from quantum network stacks, its approach to quantum network control, and it's scalability limitations that motivate this work.

\subsubsection{Graph Theoretical Tools}
To formulate the scaling protocols of the \receta framework, we require two algorithms from graph theory: Dijkstra's algorithm and Steiner trees. Dijkstra's algorithm takes as input a graph $G=(V,E)$ together with a metric $m \colon E \longrightarrow \mathbb{R}_{\geq 0}$ and two nodes $\lbrace a,b \rbrace$ and outputs a shortest path consisting of edges in $E$ from $a$ to $b$ with regards to the metric $m$. Dijkstra's algorithm is used by many applications and has a run-time complexity of $\mathcal{O}(n^2)$, where $n = |V|$. Steiner trees correspond to the natural extension of the shortest-path problem solved by Dijkstra's algorithm to multiple terminal end nodes. That is, the solution to a Steiner tree problem for a set of nodes $N$ on a graph $G = (V,E)$ is a minimal tree with regards to a metric $m$ connecting all nodes in $N$ by edges in $E$ without a cycle. Most problems involving Steiner trees are NP-hard, and hence it is believed that no classical efficient algorithm exists to compute such a minimal tree.

\subsubsection{Layered Quantum Network Stacks}
As mentioned in the introduction (Section~\ref{sec:introduction}), early works followed a hierarchical approach to organize the responsibilities and tasks in a quantum network, mainly inspired by the OSI model for classical networks~\cite{Zimmermann88}. To be precise, in the literature three main stack models were mainly pursued \cite{VanMeterStack1,WehnerStack1,WehnerStack2,WehnerStack3,Pirker_2019}. As the organization of a quantum network and its functions are vital to understanding the motivation of this work, we will discuss each of them briefly.

The first model was introduced by Van Meter et al.~\cite{VanMeterStack1}; it comprises at least four layers. The lowest layer of the model attempts to generate entanglement, i.e., Bell states, and above that resides a layer for link entanglement management. Moving upwards, the stack nests layers of error management and quantum state propagation. Error management carries out entanglement purification tasks, and state propagation performs entanglement swapping, reflecting early quantum repeater protocols \cite{1GRepeater}. In this stack model, applications initiate requests on the highest layer, and the requests pass through all these layers down and propagate again upwards as the network devices carry out the operations to generate end-to-end entanglement. We point out that this model is very compatible with recursion, as also evident from its extension work introducing the Quantum-Recursive-Network-Architecture (QRNA) \cite{VanMeterQRNA}. Having recursions in networks, like in QRNA, is believed to help manage the scalability of a quantum network as it scales in the number of nodes and links.

The second model~\cite{WehnerStack1,WehnerStack2,WehnerStack3}, introduced by the QuTech research institute at TU Delft University, is an exact mapping of the TCP/IP stack into quantum networks. It has physical and link layers at the bottom of the stack that work together to facilitate robust entanglement generation. Above the link layer operates the network layer, responsible for establishing end-to-end entanglement in terms of Bell states. The transport layer consequently performs quantum transmission, e.g., quantum teleportation. Finally, a top application layer interfaces with users and/or applications to initiate requests.

The third model for quantum network stacks was developed at the University of Innsbruck~\cite{Pirker_2019}. Similarly, the two lower layers aim to generate entanglement, referred to as physical and connectivity layers. However, unlike the previous two models, the stack of~\cite{Pirker_2019} targets mainly entanglement-based quantum networks utilizing multipartite states as pre-shared entanglement. This is also reflected in the remaining two layers, namely the link layer and the network layer. Both of these layers consume pre-shared, maintained entanglement to fulfill a request. This entanglement, referred to as network state, is kept alive using entanglement purification. The nodes of the network consume the network state to generate target states upon requests.

The common denominator of the aforementioned models is that they identify building blocks of a quantum network in terms of network function, e.g., entanglement distribution, entanglement purification, and swapping, but organize the network functionalities in a layered stack.  However, when implementing the control plane of quantum networks, these layered stacks do not map well to the software implementation of quantum network functions and their interactions. This observation led to the introduction of the \receta framework for quantum network control.

\subsubsection{\receta Framework for Quantum Network Control}

\begin{figure}
    \centering
    \includegraphics[trim={0.5cm 1cm 0.5cm 1cm}, clip, width=\columnwidth]{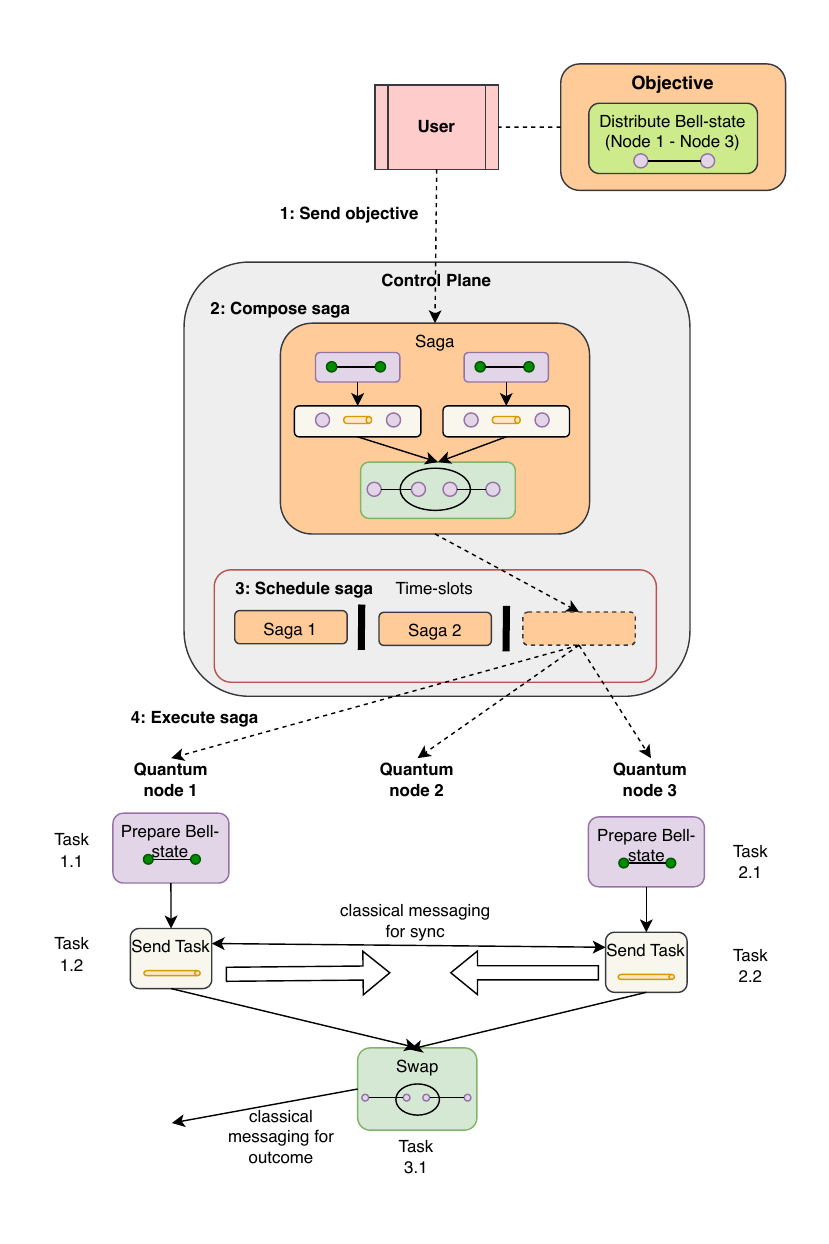}
    \caption{A centralized representation of \receta's operational mode, reproduced from~\cite{pirker2026centralizingtaskbasedapproachquantum}. (1) A user or application sends an objective to the controller of the network which in turn (2) derives a saga composed of elementary tasks, exploiting the available resources of the quantum network. Once ready, (3) the controller schedules the saga for execution in the network. Finally, (4) the controller initiates the saga execution by the nodes of the network.}
    \label{fig:flow}
\end{figure}

The goal of the resource-centric, task-based approach to quantum network control, as also stated in~\cite{Pirker2025}, lies in streamlining and optimizing the execution of functions in a quantum network. For that purpose, the framework identifies three resources: channels, entanglement, and classical messaging. These resources are physically motivated, as nodes use channels to send qubits to other nodes, while entanglement serves as a resource to execute tasks. For example, nodes can send qubits in terms of teleportation or execute gates in terms of measurement-based quantum computing by consuming entanglement. Lastly, classical messaging constitutes a fundamental resource and will impact the delay incurred by protocol execution. This directly impacts the fidelity of quantum states, as their coherence rapidly decays over time.

Tasks consume/use resources and, if not measured, output resources. The most basic task \receta identifies corresponds to sending a qubit through a channel. Other tasks may use this most fundamental task to define other elementary tasks. For example, an entanglement distribution task such as the midpoint protocol~\cite{Jones_2016} uses channels as a resource, and it outputs a Bell-state as a new resource. An entanglement purification task~\cite{Dür_2007}, for instance, takes as input two (or more) shared Bell-states (or multipartite states) and outputs, probabilistically for recurrence-type distillation (for example \cite{Deutsch96}), a Bell-state with higher fidelity (or a multipartite state). A more comprehensive list of elementary tasks was provided in the original work \cite{Pirker2025}.

The operational model in the \receta framework (see Fig.~\ref{fig:flow}) commences when one of the nodes running a networked application formulates its request in terms of an objective and sends it to the control-plane. Such an objective describes at a high-level what should be done without specifying how; it may include quality criteria, such as minimum fidelity or request cut-off time. The control-plane, which can be either centralized or decentralized, is now in charge of finding a workflow (saga or \receta) acting on the resources of the network via tasks to achieve the objective. The component in charge of taking an objective and transforming it into a saga is referred to as a \textit{saga composer}. The control-plane then schedules the saga and triggers its execution at the appropriate time.

We note that finding such a saga heavily depends on the objective. For instance, the algorithm for generating a Bell state between two nodes in a network will heavily differ from the algorithm for generating a multipartite entangled quantum state. However, both of them have in common that the saga composer faces an optimization problem. Particularly, to derive a saga the saga-composer must find the optimal sequence of tasks that use the available resources of the network in the most efficient way. The situation becomes even more involved when taking into account numerous entangled states shared between the nodes of the network.

\paragraph{Saga Composition is not the same as Entanglement Routing}

We point out that saga composition is not equivalent to entanglement routing, even though it may use protocols and ideas from it. The goal of entanglement routing is to find a way to distribute quantum entanglement between two (or more) nodes~\cite{Abane2025}. In the \receta framework, the request to generate entanglement corresponds to an objective, whereas the method of achieving that objective corresponds to a saga. Hence, entanglement routing corresponds to a specific kind of objective. The \receta framework goes beyond entanglement routing, as it not only combines purification and swapping tasks, like in repeater protocols, but also takes into account other tasks, e.g., utilizing and manipulating multipartite entanglement, executing remote gates, or directly sending qubits across channels. Therefore, the search space for achieving an objective gets much larger than in traditional entanglement routing problems.

\paragraph{Limitations of the \receta Framework} \label{sec:limitations}

As discussed in the introduction, the original \receta framework may face challenges when scaling to quantum networks composed of several thousands of nodes, sharing potentially thousands of entangled states.
Specifically, the two main limitations when it comes to scaling the \receta framework are the following:

\begin{itemize}
    \item \textbf{Classical messaging overhead:} As the original proposal outlined, all resources in the network must be tracked by the control-plane. Since entangled states correspond to resources, nodes send messages every time a new entangled state is generated. In a large scale network with high entanglement distribution rates this turns very soon into a problem, as thousands of messages will increase the latency of the network. As a consequence, the control-plane, in charge of tracking all these entangled states, will be soon overloaded with processing all such messages.
    \item \textbf{Network size:} The control-plane, is in charge of deriving a saga to accomplish an objective by utilizing the resources of the network. The resources of the network include also entangled states,  and not only classical and quantum channels. Hence, the number of resources will not only grow with the number of nodes in the network but also with the number of entangled states distributed in the network. Due to the fact that saga derivation will involve some form of heuristics to solve the combinatorial problem of how to combine tasks on resources, the control-plane will reach its computational limits depending on either the computational capacity allocated to a centralized implementation or the consistency guarantees of a distributed approach. 
\end{itemize}

Section~\ref{sec:scalability} discusses our approach to tackle these limitations in detail.

\subsection{Approaches to Scale the \receta Framework}\label{sec:scalability}

In this section we discuss two approaches to achieve scalability in quantum networks using the \receta framework. To battle the limitations of the \receta framework (see Section~\ref{sec:limitations}) we propose two new concepts to handle the growth of quantum networks:

\begin{enumerate}
    \item \textbf{Transient Resources:} This concept discusses ways how to handle the \emph{classical messaging overhead} in quantum networks generating entangled resources while running a saga. This is highly relevant for entanglement-based quantum networks, or network aiming at distributing entanglement over distance. The concept introduces two kinds of resources types and differentiates between them in the network when it comes to messaging and tracking.
    \item \textbf{Network Segmentation:} To handle the growth of \emph{network size} in terms of nodes and resources we discuss two different protocols, both relying on network segmentation. We use segmentation to effectively reduce the complexity of saga derivation in a single segment, and propose to segment larger networks into smaller parts to achieve scaling.
\end{enumerate}

\subsubsection{Problem Setting} \label{sec:problem_setting}

\begin{figure}
    \centering
    \includegraphics[clip, width=\columnwidth]{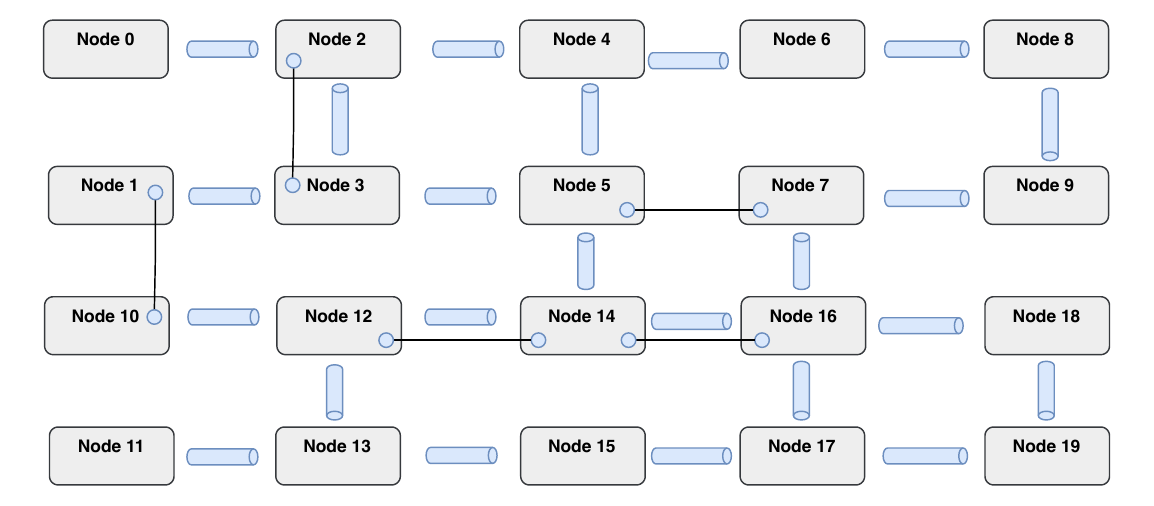}
    \caption{In the setting we study, the nodes in a quantum network connect via channels (tubes), and entangled states (circles connected by lines). The channel topology can be arbitrary, as also the entanglement topology.}
    \label{fig:problem:network}
\end{figure}

We assume an arbitrary sized quantum network using the \receta framework to quantum network control, comprising $n$ nodes. These nodes connect in terms of quantum channels or entangled states, corresponding to a graph $G=(V,E)$. The vertices in $V$ are the nodes of the network, and the edges in $E$ are either quantum channels or entangled states shared between the nodes.
% Nodes are connected by an arbitrary quantum channel topology with each other, and potentially share pre-generated, kept-alive, entanglement. 
Such a network is depicted in Fig. \ref{fig:problem:network}.

We also assume there exists an efficient addressing scheme that allows the control-plane to identify nodes within segments. One possible scheme is to use the ideas of \cite{VanMeterQRNA}, and implement addressing in a hierarchical manner, like for example $s.n$ where $s$ denotes the segment number and $n$ the node number in that segment. This scheme could be nested when having multiple layers.

\subsubsection{Transient Resources}\label{sec:scalability:transient}

In the original work, the authors of \cite{Pirker2025} stated that all resources in a quantum network must be tracked, including also entangled states. Naturally the questions arises, if this is indeed really necessary, or whether this will degrade the performance of a network unnecessarily. For example, consider a grid network without having any entanglement distributed. If the objective corresponds to generating a Bell-state between the top-left node and the bottom-right node, the saga-composer will derive a sequence of link-level entanglement distribution tasks and combine the resulting states with entanglement swaps. We observe that this will generate many intermediate Bell-states during saga execution. In the original proposal each task would trigger classical messages to the control-plane for tracking these states. However, the intermediate nodes immediately execute entanglement swapping as instructed by the saga to generate longer range entanglement. 

\begin{figure}
    \centering
    \includegraphics[clip, width=\columnwidth]{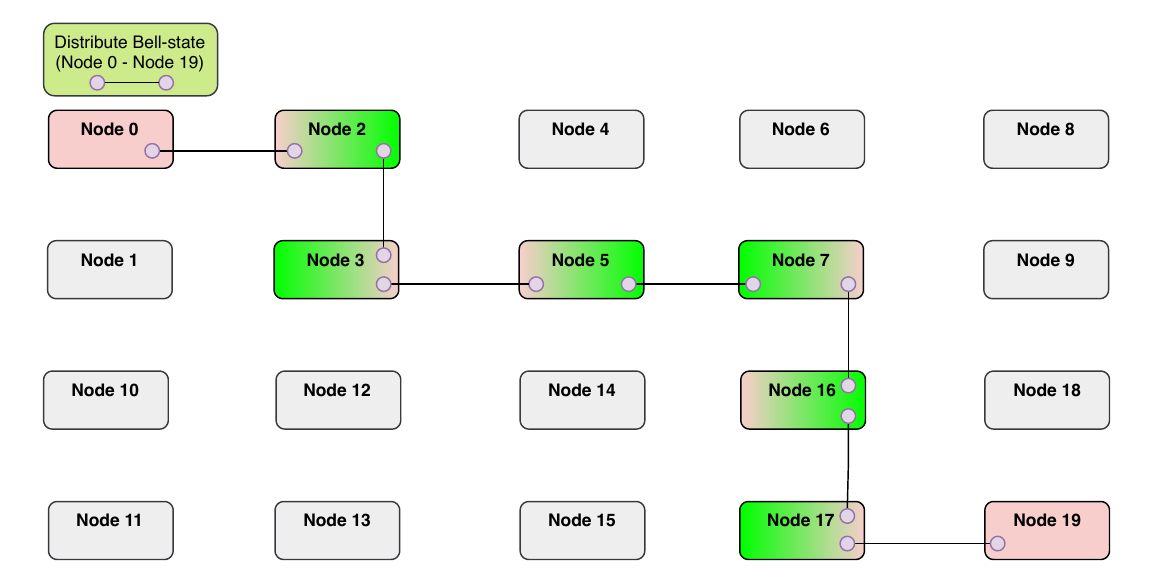}
    \caption{We introduce the notion of transient resources to reduce the amount of classical messages sent across a quantum network. For all intermediate entangled states generated during the execution of a saga, only the nodes directly involved in the utilization of that state require knowledge about them. All other nodes of the network do not need to track these states, or know about them.}
    \label{fig:scalability:transient}
\end{figure}

The crucial observation is the following: \emph{only the nodes involved in the saga must know about these intermediate Bell-states. All nodes of the network not involved in the saga, and crucially also the control-plane, do not have to track these intermediate states}. Broadcasting messages regarding these states solely incurs unnecessary classical traffic in the network, contributing to the coherence of persisted qubits. As a consequence, not tracking them tremendously reduces not only the amount of classical messages but also the memory and CPU consumption of nodes not involved in a saga. The situation is depicted in Fig. \ref{fig:scalability:transient}. Therefore, we propose to not track these intermediate, transient, states as resources in the control-plane. Only nodes explicitly requiring knowledge about them should receive messages from other involved nodes.

\subsubsection{Network Segmentation}\label{sec:scalability:segmentation}

\begin{figure}
    \centering
    \includegraphics[clip, width=\columnwidth]{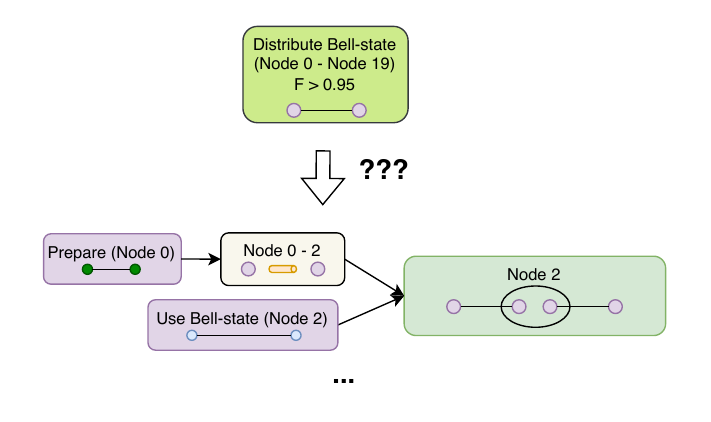}
    \caption{The problem in saga-derivation: A node sends an objective to the control-plane, and the control-plane must derive a saga accomplishing the objective. In this figure, the objective is to generate Bell-state between Node 0 and Node 19 of fidelity $> 0.95$.}
    \label{fig:scalability:saga_question}
\end{figure}

Recall that when any of the nodes in the network sends an objective to the control-plane, the control-plane is in charge of deriving a saga in terms of tasks to accomplish the objective. We note that this derivation algorithm to determine which tasks to use (e.g., sending a qubit, generate entanglement, or perform entanglement swapping), carried out by a saga-composer, depends on the objective, and can be formulated as an optimization problem over the resource of the network, see also Fig. \ref{fig:scalability:saga_question} for an illustration.
Solving such an optimization problem in a large scale network becomes very soon either untractable, or requires too much computation time. As a consequence, the time to derive a saga may exceed the coherence time of qubits in memory.

We propose the use of network segmentation to solve this problem. Instead of having one large network, the entire quantum network is divided into smaller, more manageable parts, referred to as segments. The idea of network segmentation is to hide internal resources of a segment from other segments when deriving sagas. Each segment contains its own control-plane implementation, including a saga-composer and all other necessary control component. As a result of dividing a quantum network into segments, we differentiate two kinds of resources:

\begin{itemize}
    \item Intra-segment resources: Resources that are internal to a segment, and not shared with any other segment. Other segments do not need to know about the existence of these resources.
    \item Inter-segment resources: Resources shared between two, or even more segments. 
\end{itemize}

% \begin{figure}
%     \centering
%     \includegraphics[clip, width=\columnwidth]{figs/scalability_segmentation.pdf}
%     \caption{Dividing a quantum network of 20 nodes into smaller segments: The entire network is composed into five segments. From this we naturally encounter intra-segment and inter-segment resources.}
%     \label{fig:scalability:segmentation}
% \end{figure}

To derive sagas in quantum networks comprising multiple segments, we introduce a third kind of resource and task, namely virtual resources and virtual tasks. A virtual resource is a resource necessary to accomplish an objective but without making any assumptions on how this resource is generated. For example, a virtual resource could be a Bell-state spanning a segment between two specified ingress- and egress-node of that segment. Other examples of a virtual resource could be a GHZ state. The saga-composer of a segment uses virtual resources in saga composition as a placeholder for other segments. Only the segment in charge of generating the virtual resource will know about the (sub-)saga that generates the resource. Crucially, other segments may still act on the parts of a virtual resource accessible to them (e.g., a qubit of a Bell-state). In a similar way we can also formulate virtual tasks. For instance, if the goal is to send a qubit from an ingress-node of a segment to an egress-node, we can formulate this goal as a virtual task in a saga, without needing to know the concrete steps of how to send the qubit through the segment or its path.

% \begin{figure}
%     \centering
%     \includegraphics[clip, width=\columnwidth]{figs/scalability_virtual_resource.pdf}
%     \caption{Virtual resources hide intra-segment resources of the segment. Instead of needing to know all internals, a virtual resource corresponds to a placeholder in inter-segment saga derivation, and the saga-composer of the segment the virtual resource belongs to is in charge of deriving a saga how to accomplish this resource.}
%     \label{fig:scalability:virtual_resource}
% \end{figure}

Virtual resources are a very powerful concept. As clarified above,  they hide the internal resources of a segment to the control-plane of other segments. This reduces the amount of memory, but also the complexity for saga derivation, as we analyze in section \ref{sec:complexity-analysis} rigorously. 
In the following subsections, we discuss two different protocols for saga derivation using segmentation that utilize virtual resources.

% We point out that virtual resources and virtual tasks are not limited to Bell-states only. For example, if an objective corresponds to generating a GHZ state among several nodes, a control-plane may build a path towards another segment in terms of a Bell-state and demand generating a GHZ state as virtual resource. To complete the objective, the saga uses the Bell-state to the boundary of the segment together with an entanglement swap on the virtual resource, as also depicted in Fig. \ref{fig:scalability:virtual_resource:ghz} 

% \begin{figure}
%     \centering
%     \includegraphics[clip, width=\columnwidth]{figs/scalability_virtual_resource_ghz.pdf}
%     \caption{Virtual resources are not limited to Bell-states only, also other entangled states such as GHZ states could be requested by a saga-composer. In this example, the control-plane aims at generating a GHZ state, and it constructs a Bell-state towards the boundary of its segment, demands a GHZ state with the end-nodes involved together with an entanglement swap. This completes the demanded objective.}
%     \label{fig:scalability:virtual_resource:ghz}
% \end{figure}

% For segmentation we divide the quantum network into smaller, arbitrary-sized quantum network segments, and we assume that one of the nodes in a segment sends an objective, involving at least one node from another quantum network segment, to the control-plane of the segment. 
% In the figures of the remainder of this section we illustrate the two protocols for the objective of establishing a Bell-state between two nodes in two different segments.

\paragraph{Graph-based Saga-derivation}\label{sec:scalability:segmentation:graph}

In the first protocol, the algorithm to derive a saga comprises three steps. 

\begin{itemize}
    \item Step 1: The control-plane of the initiating segment builds a graph of how the network segments connect in terms of inter-segment resources, referred to as segmentation graph. The vertices of the segmentation graph correspond to segments, and the edges to inter-segment resources. The resources are either quantum channels between nodes of neighboring segments or entangled states shared between nodes of the segments. This graph captures the connectivity between segments. Based on this graph and a metric, the control-plane of the initiating segment derives a Steiner tree from the initiating node to all end segments of the objective. The result of this step corresponds to minimum spanning tree which includes not only the end segments but also all segments that will be involved in the saga derivation and its execution. We note that for point-to-point requests, such as generating a Bell-state, the Steiner tree will collapse into a shortest path in terms of a Dijkstra path. We comment on the metric below.
    \item Step 2: Using the Steiner tree of step 1, the control-plane of the initiating segment derives a saga for achieving the objective. For that purpose, the saga-composer of the initiating control-plane uses virtual resources as placeholders for the saga parts of all other foreign segments: The saga-composer of the initiating segment composes only the parts of its own segment into concrete tasks. For all other segments it places virtual resources such that the saga achieves the objective. This reduces and limits the complexity at the initiating control-plane: By demanding virtual resources from other segments the initiating segment defers the generation of them into the respective segment. We point out that this aligns with the ideas of the \receta framework, as each segment itself is in charge of keeping track of its internal resources and tasks.
    \item Step 3: All segments receive their virtual resources and tasks from the initiating segment's saga-composer/control-plane and derive internal sub-sagas generating the demanded virtual resources. For that purpose the saga-composers inspect the resources within the segment and compose concrete, yet internal (with respect to the segment), tasks. We note that these tasks will only involve intra-segment resources, and combine the inter-segment resources from the  Steiner tree to complete the objective. 
\end{itemize}

\begin{figure}
    \centering
    \includegraphics[clip, width=\columnwidth]{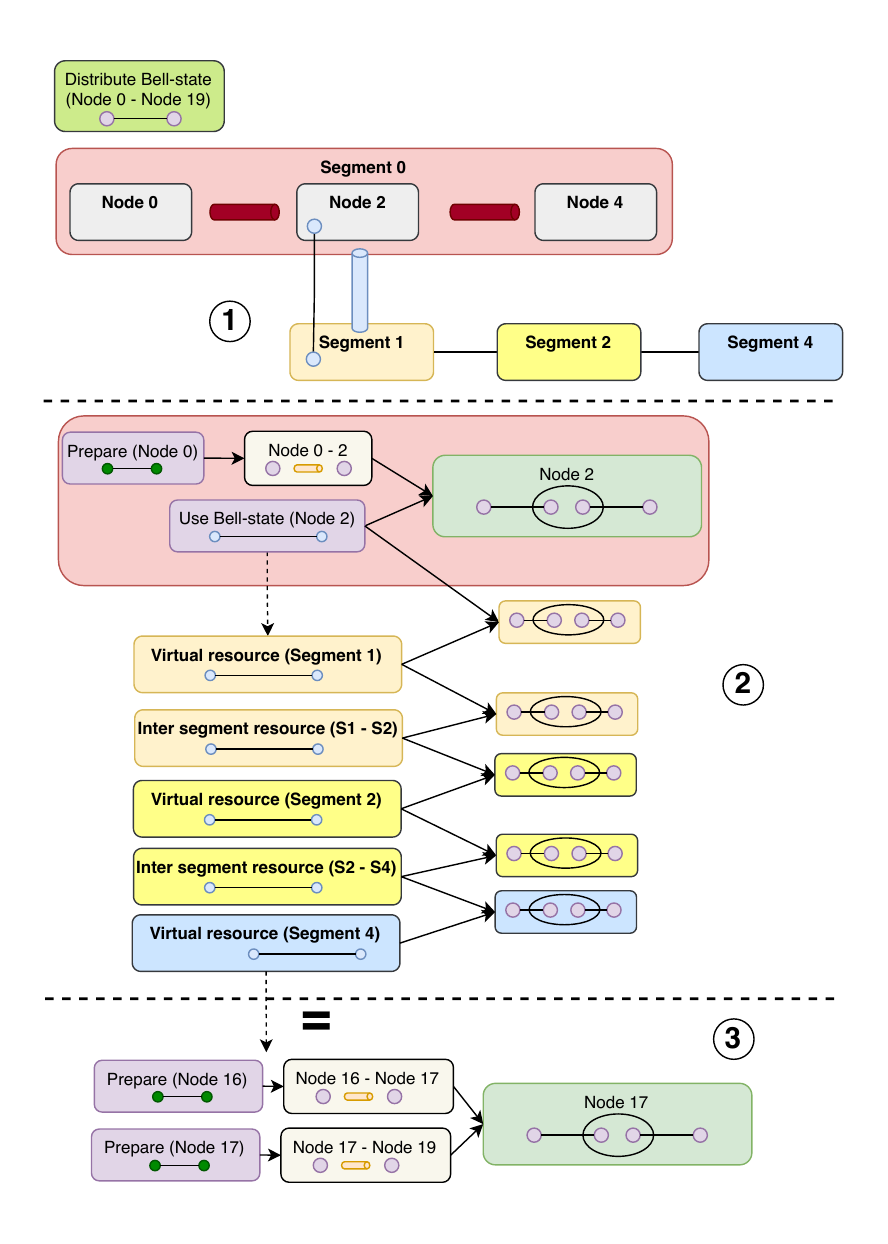}
    \caption{The figure summarizes the three steps for the graph-based saga derivation protocol: In the first step the initiating control-plane computes a Steiner tree comprising all segments that will participate in the saga. Next, the saga-composer of the initiating control-plane creates a saga to achieve the objective in step 2. This saga comprises concrete tasks for the initiating segment and virtual resources and virtual tasks for all other segments. In the last step (step 3) all saga-composers of the other control-planes compose a saga for their own segment that generates the virtual resources or carries out the virtual task.}
    \label{fig:scalability:graph:complete}
\end{figure}

The entire algorithm is graphically depicted in Fig. \ref{fig:scalability:graph:complete}. We also comment on the metrics necessary to score intra- and inter-segment resources: These metrics will depend on the type of resources and the objective the segments attempts to achieve. For example, for distributed Bell-states, the fidelity of the entangled states could be useful as a metric whereas for a channel the noise type together with its strength could give a hint for metrics. However, identifying suitable metrics for this problem setting is left for future works.

\paragraph{Gateway-based Saga-derivation}\label{sec:scalability:segmentation:gateway}

The second protocol we present also uses virtual resources and virtual tasks. However, instead of step 1 of the graph-based saga derivation, the initiating control-plane uses a gateway for segments not directly connected to the network segment or not known by its routing database. This is motivated by the following observation: \emph{In the graph-based saga-derivation protocol the initiating control-plane first generates the segmentation graph, and from this a Steiner tree. The purpose of these steps is to infer the segment connectivity in terms of inter-segment resources, and determines which network segments must participate in a saga to complete the objective}. We note that this approach will likely run into scalability issues for large scale networks with small segments. This is due to the fact that the segmentation graph grows with the number of segments.

Routing and gateways correspond to a well-studied concept in classical computer networks. In classical routing devices forward all packets for unknown addresses to a default node, referred to as gateway. We apply this concept in the \receta framework. In particular, we equip each segment with a routing database, capturing the connectivity of segments, and a gateway segment. The resource management of a segment keeps track of the inter-segment resources via routing. We point out that we do not make any assumptions about the routing protocol, and do not propose a routing protocol. Instead we require a routing protocol which establishes partial knowledge of the inter-segment resources of a quantum network. Importantly, in case a segment does not contain an entry for an end-node of an objective in its routing database, the control-plane will use the gateway segment instead. For illustration purposes, we assume from now on that the control-plane of each segments only knows about directly connected segments (in terms of entanglement or quantum channels). 

\begin{figure}
    \centering
    \includegraphics[clip, width=\columnwidth]{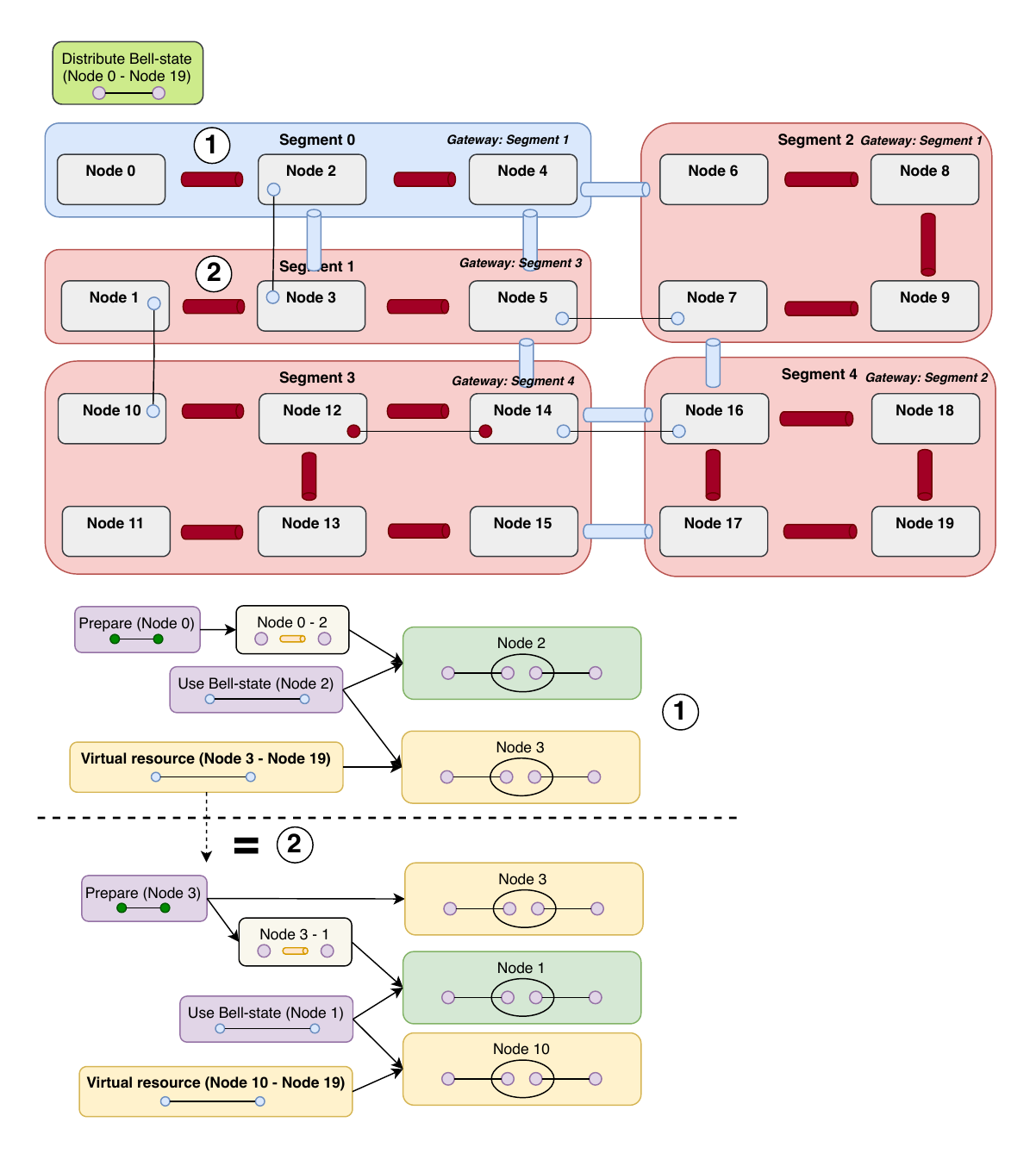}
    \caption{The figure depicts the gateway-based saga derivation protocols: In the step 1, the initiating control-plane checks its routing database for information on how to reach the terminal nodes of the objective. If no entry for a terminal node is found, the control-plane will use the exit node to the gateway segment. Next, the saga-composer of the initiating control-plane derives the tasks necessary for its own segment, and places virtual resources to the terminal nodes in the tasks involving the exit nodes of the segment. Ultimately, the virtual resource requests are forwarded to the segments connecting to the exit nodes. In step 2, the control-planes of these segments perform again step 1, that is identifying a path to an exit node, deriving its own part of the saga, and placing again virtual resources to the terminal nodes.}
    \label{fig:scalability:gateway:complete}
\end{figure}

The gateway-based saga derivation can be described by the following steps (see Fig. \ref{fig:scalability:gateway:complete}):

\begin{itemize}
    \item Step 1: The initiating control-plane checks how to reach the other terminal nodes of the objective by inspecting its routing database. If the control-plane finds an entry in the routing database for a terminal node of the objective, the control-plane will use the identified exit node during saga composition. If the control-plane does not find an entry it will use the exit node to the gateway segment instead. The saga-composer of the initiating control-plane uses the chosen exit nodes to other segments when composing its own tasks during saga composition. To complete the objective, the saga-composer of the initiating control-plane places virtual resources to the terminal nodes of the objective, together with the necessary virtual tasks, in the saga which complete the objective. This is the key difference to the graph-based protocol: Instead of composing the saga's global structure via fine-grained virtual resources (which requires some form of global knowledge at the level of segments), the saga-composer of the initiating node here demands a virtual resource to the terminal node of the objective instead. Importantly, this only requires local/partial knowledge of the whole network but requires reliance and consistency of the routing protocol, which we leave for future work.
    \item Step 2: The saga-composer of the initiating control-plane forwards the virtual resources towards the terminal nodes to the respective control-planes of the segments identified in step 1. The control-planes of these segments inspect the requested virtual resource, and iterate step 1. That is, the control-planes inspect their routing databases if the end-nodes are reachable, the saga-composers create the respective tasks for their own segments and place again a virtual resources for the next segments. It must be noted that this process eventually reaches the control-planes of the segments of the  terminal nodes.
\end{itemize}

% The gateway-based saga derivation protocol is summarized in .

In contrast to the graph-based saga-derivation the gateway-based saga-derivation does not require global knowledge. It can be seen as a distributed approach to saga derivation where each control-plane/segment has only partial knowledge about the entire network. It must be noted that both protocols can also use virtual tasks besides virtual resources.

\subsection{Complexity Analysis} \label{sec:complexity-analysis}

We compare the critical-path, peak-memory, and message complexity of graph-based and gateway-based saga derivation for an objective that distributes a GHZ state among nodes located in $k$ terminal segments. The analysis includes selecting the inter-segment connection structure and constructing the concrete tasks within the participating segments. It excludes scheduling and execution of the resulting saga.

\subsubsection{Notation and Assumptions} \label{subsec:complexity-assumptions}

Recall that the physical quantum network contains $n$ nodes. Let
\[
    G_{\mathrm{seg}}
    =
    \left(V_{\mathrm{seg}},E_{\mathrm{seg}}\right)
\]
denote the segmentation graph, where vertices represent network segments and edges represent inter-segment resources. Table~\ref{tab:complexity-notation} summarizes the notation used in the analysis.

\begin{table}[t]
    \centering
    \caption{Notation used in the complexity analysis.}
    \label{tab:complexity-notation}
    \begin{tabular}{p{0.15\linewidth} p{0.76\linewidth}}
        \hline
        Symbol & Description \\
        \hline
        $n$
            & Total number of physical nodes in the quantum network. \\
        $s$
            & Number of network segments,
              $s=|V_{\mathrm{seg}}|$. \\
        $r$
            & Number of inter-segment resources,
              $r=|E_{\mathrm{seg}}|$. \\
        $k$
            & Number of terminal segments in the GHZ-state objective. \\
        $n_i$
            & Number of physical nodes in segment $i$. \\
        $r_i$
            & Number of intra-segment graph edges considered by the
              shortest-path computation in segment $i$. \\
        $\ell_i$
            & Number of concrete tasks in the local saga fragment produced
              by segment $i$. \\
        $v_i$
            & Number of virtual resources retained by segment $i$ for the
              current saga. \\
        $\mathcal{P}$
            & Set of segments participating in the graph-based saga, with
              $p=|\mathcal{P}|$. \\
        $\mathcal{T}_{\mathrm{gw}}$
            & Rooted inter-segment tree constructed by gateway-based saga
              derivation, with $g=|V(\mathcal{T}_{\mathrm{gw}})|$. \\
        $\Pi$
            & Set of root-to-leaf branches in
              $\mathcal{T}_{\mathrm{gw}}$, where each branch is an ordered
              sequence of participating segments. \\
        $D_{\mathrm{gw}}$
            & Depth of $\mathcal{T}_{\mathrm{gw}}$, measured as the maximum
              number of parent-child edges on a root-to-leaf branch. \\
        $q_i$
            & Number of destination-route entries stored in the routing
              database of segment $i$. \\
        \hline
    \end{tabular}
\end{table}

We make the following assumptions. First, the metrics associated with inter-segment resources are stored directly, so retrieving one metric takes $O(1)$ time. Second, the control-planes communicate over an all-to-all classical control network. Third, we consider the derivation of a single objective and therefore include the processing of the segmentation graph in the derivation cost. Fourth, graph-based derivation expands all virtual resources in parallel after selecting the inter-segment tree. Finally, gateway forwarding is loop-free, does not revisit a segment, and eventually reaches all terminal segments. Hence, the gateway-derived inter-segment structure is a tree.

For the memory and message analysis, we additionally assume that the segmentation graph and routing databases are already populated and current. We exclude background topology advertisements, resource-state dissemination, and routing-table maintenance from the per-objective message complexity. Each segment stores only its local saga fragment and retained virtual resources; no control-plane stores the complete concrete saga. A local saga fragment containing $\ell_i$ tasks requires $O(\ell_i)$ memory. Segment $i$ retains each of its $v_i$ virtual resources because it may need to access task outputs associated with that resource, such as an identifier or completion confirmation. We assume that a virtual-resource description, including its identifier and references needed to access its outputs, requires $O(1)$ space. Control messages likewise contain only virtual-resource descriptions and constant-size references; they do not contain or return the concrete tasks of foreign segments.

Within participating segment $i$, the saga-composer uses a single-source shortest-path-tree computation to connect a selected local source or fusion node to the required local terminals and segment-boundary nodes. Using Dijkstra's algorithm with a binary heap, this computation takes
\[
    O\left((n_i+r_i)\log n_i\right)
\]
time. Instantiating the concrete tasks of the resulting local saga fragment takes $O(\ell_i)$ time. The total local saga-composition time is therefore
\begin{equation}
    C_i
    =
    O\left((n_i+r_i)\log n_i+\ell_i\right).
    \label{eq:local-composition}
\end{equation}
The corresponding local working memory, including the intra-segment graph, shortest-path state, local saga fragment, and retained virtual resources, is $O(n_i+r_i+\ell_i+v_i)$.

\subsubsection{Graph-Based Saga Derivation}
\label{subsec:graph-complexity}

In graph-based saga derivation, the saga-composer of the initiating segment constructs the segmentation graph and computes a Steiner tree connecting the $k$ terminal segments. We first consider exact computation of a minimum Steiner tree. The tree may contain non-terminal segments when their inclusion reduces the total cost of the selected inter-segment resources.

The minimum Steiner-tree problem in a general weighted graph is NP-hard. The dynamic program of Dreyfus and Wagner~\cite{DreyfusWagner1971} computes an exact minimum Steiner tree with exponential dependence on the number of terminals. In particular, its running time can be expressed as~\cite{FeldmannRai2021}
\begin{equation}
    T_{\mathrm{Steiner}}(s,k)
    =
    O\left(
        3^k s+
        2^k s^2
    \right).
    \label{eq:steiner-complexity}
\end{equation}
Constructing or processing the segmentation graph requires $O(s+r)$ time. Because the segmentation graph is simple and therefore $r=O(s^2)$, this cost is subsumed by the exact Steiner-tree bound above. 
The graph-based protocol does not require the Steiner tree to be computed exactly. An approximate Steiner-tree algorithm may instead be used to reduce the inter-segment planning time. This replaces the exact Steiner-tree complexity above with the complexity of the selected approximation algorithm, at the cost of no longer guaranteeing a minimum-cost inter-segment tree. In the remainder of this analysis, we consider exact Steiner-tree computation to characterize the cost of obtaining an optimal inter-segment tree.

After the Steiner tree is selected, the initiating control-plane can contact all participating segments directly. The corresponding control-planes construct their local saga fragments in parallel. Consequently, this phase is governed by the slowest participating segment:
\[
    \max_{i\in\mathcal{P}} C_i.
\]
Substituting~\eqref{eq:local-composition}, the critical-path complexity of graph-based saga derivation is
\begin{equation}
\begin{split}
    T_{\mathrm{graph}}^{\mathrm{GHZ}}
    =
    O\Bigg(
        &3^k s+
        2^k s^2 \\
        &+
        \max_{i\in\mathcal{P}}
        \left\{
            (n_i+r_i)\log n_i+\ell_i
        \right\}
    \Bigg).
\end{split}
\label{eq:graph-ghz-complexity}
\end{equation}
The first two terms result from exact global Steiner-tree computation. The maximum term results from parallel local saga construction. Thus, the total computational work of the participating segments may be larger, but their local composition times do not accumulate on the critical path.

The initiating control-plane stores the segmentation graph and the state used by the exact Steiner-tree algorithm, but it does not store the concrete saga fragments of foreign segments. The segmentation graph requires $O(s+r)$ memory. The dynamic program stores values indexed by a segmentation-graph vertex and a subset of the $k$ terminal segments, requiring $O(2^k s)$ memory. Participating segment $i$ requires $O(n_i+r_i+\ell_i+v_i)$ local working memory. Therefore, the peak memory required at any control-plane is
\begin{equation}
\begin{split}
    M_{\mathrm{graph}}^{\mathrm{peak}}
    = O\Bigg(
    \max\Bigg\{
        &s+r+2^k s+n_0+r_0+\ell_0+v_0, \\
        &\max_{i\in\mathcal{P}}
        \left\{n_i+r_i+\ell_i+v_i\right\}
    \Bigg\}
    \Bigg),
\end{split}
\label{eq:graph-memory}
\end{equation}
where segment $0$ denotes the initiating segment. The first term includes both the global state required by graph-based derivation and the initiating segment's local saga state.

The initiating control-plane sends one expansion request to each of the other $p-1$ participating segments. Because foreign segments retain their concrete local saga fragments, these fragments are not returned to the initiating control-plane. Hence, the message count for distributing the virtual-resource requests is
\begin{equation}
    N_{\mathrm{graph}}^{\mathrm{msg}}
    =p-1=O(p).
    \label{eq:graph-messages}
\end{equation}
All requests can be sent concurrently over the all-to-all classical control network, so this distribution requires one, or $O(1)$, sequential communication round. Under the constant-size virtual-resource assumption, the total communication volume is
\begin{equation}
    B_{\mathrm{graph}}=O(p).
    \label{eq:graph-volume}
\end{equation}

\subsubsection{Gateway-Based Saga Derivation}
\label{subsec:gateway-complexity}

Gateway-based saga derivation does not construct a global segmentation graph or compute an exact minimum Steiner tree. Instead, each control-plane examines the unresolved terminal segments and groups them according to the routes stored in its routing database. If no applicable route is available, the composer uses its default gateway.

The composer then calculates one local shortest-path tree, instantiates its concrete tasks, and creates virtual resources for the downstream terminal groups. Once multiple virtual resources have been created, their expansions can proceed concurrently. Saga construction nevertheless remains sequential along each root-to-leaf branch because a downstream composer cannot begin until its parent has created the corresponding virtual resource.

For a root-to-leaf branch $\pi\in\Pi$, the accumulated local-composition time is
\[
    \sum_{i\in\pi} C_i.
\]
Different branches may be expanded in parallel, so the critical path is the branch with the largest accumulated composition time. Substituting~\eqref{eq:local-composition} gives
\begin{equation}
    T_{\mathrm{gateway}}^{\mathrm{GHZ}}
    =
    O\Bigg(
        \max_{\pi\in\Pi}
        \sum_{i\in\pi}
        \left[
            (n_i+r_i)\log n_i+\ell_i
        \right]
    \Bigg).
\label{eq:gateway-ghz-complexity}
\end{equation}
Equation~\eqref{eq:gateway-ghz-complexity} omits routing-table lookup and classical message-transmission overhead. These operations add overhead at each stage, but do not alter the principal result that composition is sequential along each branch.

The absence of the exact Steiner-tree term does not imply that the gateway protocol solves the minimum Steiner-tree problem more efficiently. Instead, it constructs a feasible inter-segment tree incrementally without guaranteeing global optimality. The resulting tree may therefore contain more segments, use higher-cost inter-segment resources, or have greater depth than the exact minimum Steiner tree.

Gateway-based saga derivation does not require any control-plane to store the complete segmentation graph or the dynamic-programming state of an exact Steiner-tree algorithm. Segment $i$ instead stores its routing database, intra-segment graph, shortest-path state, local saga fragment, and retained virtual resources, requiring $O(q_i+n_i+r_i+\ell_i+v_i)$ memory. Since no control-plane stores the complete concrete saga, the peak memory required at any control-plane is
\begin{equation}
    M_{\mathrm{gateway}}^{\mathrm{peak}}
    = O\left(
        \max_{i\in V(\mathcal{T}_{\mathrm{gw}})}
        \left\{q_i+n_i+r_i+\ell_i+v_i\right\}
    \right).
\label{eq:gateway-memory}
\end{equation}

The rooted tree $\mathcal{T}_{\mathrm{gw}}$ has $g-1$ parent-child edges. Constructing it requires one forwarding message per edge, containing the unresolved virtual resource for the child segment. Concrete local saga fragments are retained within their respective segments and are not returned to the initiating control-plane. Therefore,
\begin{equation}
    N_{\mathrm{gateway}}^{\mathrm{msg}}
    =g-1=O(g).
    \label{eq:gateway-messages}
\end{equation}
The forwarding messages are causally dependent along each branch. With depth $D_{\mathrm{gw}}$ measured in parent-child edges, propagation requires $D_{\mathrm{gw}}=O(D_{\mathrm{gw}})$ sequential communication rounds. Because each forwarding message contains only a constant-size virtual-resource description and constant-size references, the total communication volume is
\begin{equation}
    B_{\mathrm{gateway}}=O(g).
    \label{eq:gateway-volume}
\end{equation}

\subsubsection{Comparison}
\label{subsec:complexity-comparison}

The two protocols expose different complexity tradeoffs. Graph-based saga derivation uses global knowledge to compute an inter-segment Steiner tree. When this tree is computed exactly, the protocol obtains a minimum-cost inter-segment tree, but its planning complexity has an exponential dependence on the number $k$ of terminal segments. An approximation algorithm can reduce this planning cost at the expense of the optimality guarantee. Once the selected tree is known, all participating segments can construct their local saga fragments in parallel.

Gateway-based saga derivation avoids this exact global optimization. Instead, it constructs a feasible inter-segment tree incrementally using the routing information available in each segment. Different branches can proceed concurrently once they are created, but composition remains sequential along each branch. Its critical path therefore depends on the accumulated local composition time along the most computationally expensive root-to-leaf branch. Moreover, the resulting tree is not guaranteed to minimize the selected inter-segment resource metric.

The protocols also differ in their peak-memory requirements. Graph-based derivation concentrates the segmentation graph and exact Steiner-tree state at the initiating control-plane, with exact computation contributing the $O(2^k s)$ dynamic-programming term. Gateway-based derivation avoids this centralized global and exponential-in-$k$ state. For both protocols, each segment stores only its local graph, local saga fragment, and retained virtual resources, while gateway-based segments additionally store their routing databases. Thus, no control-plane requires a complete concrete view of the distributed saga. Aggregate memory is larger than the peak bounds because all participating segments retain local state; in particular, gateway-based aggregate memory includes routing state proportional to $\sum_i q_i$.

The two protocols have message counts linear in their respective numbers of participating segments, but no concrete local saga fragments are transmitted between segments. Graph-based derivation identifies all participating segments before local saga construction and distributes its virtual-resource requests in $O(1)$ sequential communication rounds. Gateway-based derivation discovers and expands its tree incrementally, requiring $O(D_{\mathrm{gw}})$ sequential rounds. Under the constant-size virtual-resource and reference assumption, the communication volumes are $O(p)$ and $O(g)$ for graph-based and gateway-based derivation, respectively.

The choice of segment size affects all three complexity measures. For a fixed number $n$ of physical nodes, smaller segments generally reduce $n_i$ and $r_i$, lowering local computation and local working memory. However, smaller segments increase $s$ and may increase $r$, enlarging the segmentation graph and the exact Steiner-tree state. They may also increase $p$, $g$, and $D_{\mathrm{gw}}$, thereby increasing message counts and the number of gateway communication rounds. Larger segments have the opposite effect: they reduce inter-segment planning and communication but increase local computation and memory. Neither extremely small nor extremely large segments are necessarily optimal.

Graph-based derivation is most attractive when global topology information is available and the quality of the selected inter-segment tree is important. Exact Steiner-tree computation may be appropriate when $k$ is sufficiently small, whereas approximation algorithms provide an alternative for larger terminal sets. Gateway-based derivation is more attractive when avoiding global topology knowledge and centralized tree computation is more important than controlling the quality of the resulting tree. The fundamental tradeoff is therefore between \emph{global tree selection with unified state and parallel local composition} and \emph{incremental planning with distributed state and sequential local composition along each branch}.

\subsection{Numerical Simulation Results}
\label{sec:results}
In this section, we explore the scaling of the complexity analysis described in Sec.~\ref{sec:complexity-analysis} through numerical simulations. For both graph-based and gateway-based saga derivation protocols, we assume a quantum network with a total number of physical nodes $n=10^5$. The partitioning strategy considers $s \in [2,n]$ such that the produced segments are homogeneous, i.e., the number of node in a segment is given by $n_i = \frac{n}{s}$ and the number of intra-segment edges is $r_i = \bar{r} \in [n_i - 1, {n_i\choose 2}]$ across the graph. Additionally, we assume that inter-segment resources $r \in [s-1, {s\choose 2}]$, implying that both intra- and inter-segments are minimally connected.

\begin{figure}[htbp]
    \centering
    \includegraphics[width=\columnwidth]{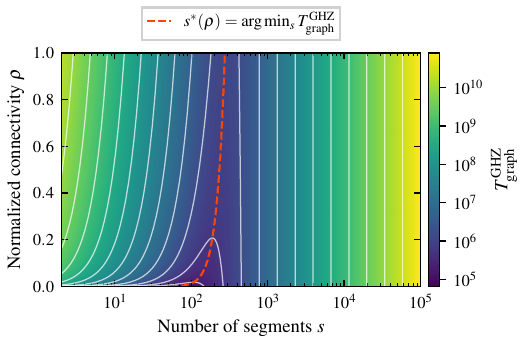}
    \caption{Scaling of the critical-path complexity of graph-based saga derivation}
    \label{fig:graph_time_contour}
\end{figure}

First we present the results concerning the graph-based saga derivation. In Fig.~\ref{fig:graph_time_contour} we show the scaling of equation~\eqref{eq:graph-ghz-complexity} as we increase the number of segments (X-axis) and sweep connectivity $\rho$ (Y-axis). We show the optimal partitioning of the network given some connectivity $s^*(\rho)$ (dashed red line), which results in the minimization of the critical path complexity ($T^{\mathrm{GHZ}}_{\mathrm{graph}}$). This leads to the following insight: \emph{for graph-based saga-derivation using homogeneous partitioning, there exists an optimal number of segments $s$ that minimizes the complexity for every $\rho$, denoted by $s^*(\rho)$}. This value is neither close to large segment sizes (too few segments) nor to small segment sizes (too many segments). Surprisingly, when varying the connectivity $\rho$ for very small values, the optimal number of segments increases rapidly; however it saturates abruptly when increasing the connectivity $\rho$ above $0.1$. In other words, when increasing the connectivity $\rho$ above $0.1$ the optimal segment size $s^*(\rho)$ does not change much any more. The minimum complexity of the graph-based saga derivation corresponds to roughly $10^6$ for the studied problem setting.

\begin{figure}[htbp]
    \centering
    \includegraphics[width=\columnwidth]{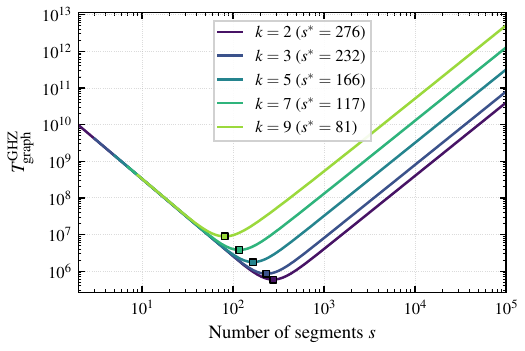}
    \caption{Scaling of the critical-path time complexity of graph-based saga derivation over $k=\{2,3,5,7,9\}$}
    \label{fig:graph_time_ksweep}
\end{figure}

In Fig.~\ref{fig:graph_time_ksweep}, we extend the previous analysis by assuming even connectivity within a segment (i.e., $\rho = 1/2$) and varying the number of terminal segments in the $\mathrm{GHZ}$-state objective $k$. The plot shows $T^{\mathrm{GHZ}}_{\mathrm{graph}}$ for $k \in \{2,3,5,7,9\}$ as the number of segments is varied over its interval. From Fig.~\ref{fig:graph_time_ksweep} we find that with increasing size of the GHZ state of the objective (i.e., the value of $k$) the optimal segment size $s^{*}$ decreases. 

\begin{figure}[htbp]
    \centering
    \includegraphics[width=\columnwidth]{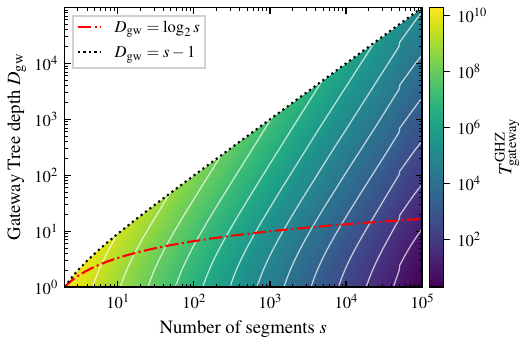}
    \caption{Scaling of the critical-path time complexity of gateway-based saga derivation}
    \label{fig:gateway_time_contour}
\end{figure}

In Fig.~\ref{fig:gateway_time_contour} we show the scaling of critical-path time complexity of gateway-based saga derivation (equation \eqref{eq:gateway-ghz-complexity}). We parameterize the gateway tree by its depth $D_{gw}$. Since different branches execute in parallel, but segments along each branch execute sequentially, the critical-path time complexity becomes
\begin{equation}
    T_{\mathrm{gateway}}^{\mathrm{GHZ}} =\mathcal{O}\left(\left(D_{\mathrm{gw}}+1\right)\left[\left(n_i+\bar r\right)\log n_i+\bar\ell\right]\right).
\end{equation}
where $\bar{\ell}$ and $\bar{r}$ are the mean number of concrete tasks at each segment and intra-segment resources, respectively. Specifically, we show both $D_{gw} = \log_2 s$ for balanced gateway trees and $D_{gw}=s-1$ for the worst-case linear depth.

For the critical-path time complexity of the gateway-based saga derivation we find that a balanced tree outperforms the worst-case scenario (linear). The critical-path time complexity for the balanced tree decreases when increasing the number of segments. This is intuitive, as increasing the number of segments in a balanced tree saturates also the depth of the tree for a fixed number of nodes $n$. As a consequence, also the complexity for saga-derivation reduces. We note that the complexity approaches a value of roughly $10^3$ for small segment sizes $s$.

\begin{figure}[htbp]
    \centering
    \includegraphics[width=\columnwidth]{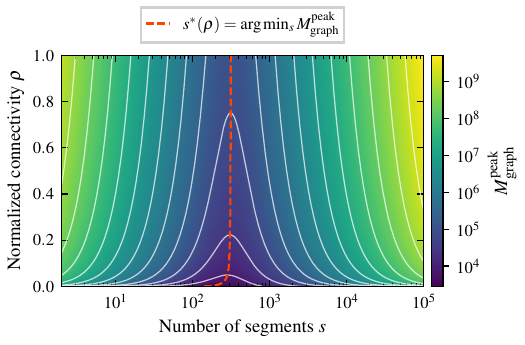}
    \caption{Scaling of the peak memory complexity of the graph-based saga derivation.}
    \label{fig:graph_memory_contour}
\end{figure}

\begin{figure}[htbp]
    \centering
    \includegraphics[width=\columnwidth]{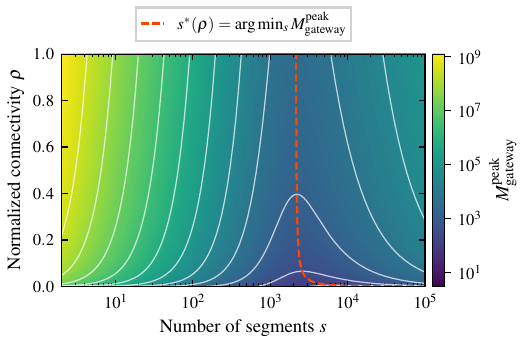}
    \caption{Scaling of the peak memory complexity of the gateway-based saga derivation.}
    \label{fig:gateway_memory_contour}
\end{figure}

For peak memory analysis we assume that $l_i$ and $v_i$ are negligible. Since the local shortest-path tree within a segment spans at most $n_i$ nodes and a segment retains at most one virtual resource per participating segment, we assume that $l_i$ and $v_i$ are subsumed by $r_i + n_i$. Additionally, since we assume inter-segment resources are homogeneous across the graph, we assume that $q_i= \frac{2r}{s}$, setting the stored routing entries to the average inter-segment degree. In Figures~\ref{fig:graph_memory_contour} and~\ref{fig:gateway_memory_contour} we show the peak memory complexity for graph- and gateway-based saga derivation, respectively.

The peak memory complexity of the graph-based saga derivation in Fig.~\ref{fig:graph_memory_contour} shows similar behavior as the time complexity (see Fig.~\ref{fig:graph_time_contour}). Here, there also exists an optimal value $s^*(\rho)$ minimizing the peak memory complexity for each $\rho$. It converges to roughly $500$ segments for the peak-memory complexity independent of the connectivity $\rho$.

The peak memory complexity of the gateway-based saga derivation in Fig.~\ref{fig:gateway_memory_contour} is similar to the peak-memory-complexity of the graph-based approach. However, instead of converging from low optimal segment sizes $s^*(\rho)$ to a saturation point it approaches this value from large numbers for $s^*(\rho)$. The value of $s^*(\rho)$ converges to roughly $2000$ segments rapidly, independent of the connectivity $\rho$. 

\section{Discussion}\label{sec:conclusions}
In this work we proposed several approaches to scale the \receta framework for quantum network control. Introducing transient resources decreases the amount of classical messaging necessary to operate the network. Network segmentation tackles the problem of growing time and memory complexity with the size of the quantum network. We presented two schemes for segmentation: graph-based saga derivation and gateway-based saga derivation. Both reduce the respective complexities tremendously, and the two schemes present a fundamental trade-off between global tree selection with parallel local saga composition and incremental planning and sequential local composition.

The complexity analysis and results provide interesting insights for GHZ states of a fixed size. For the graph-based saga derivation, we find optimal segments sizes for each connectivity $\rho$ that minimize the time complexity. Interestingly, these optimal segment sizes converge to an optimal segment size independent of the connectivity $\rho$. From this we conclude that for a fixed network size we can calculate an optimal segment size independent of the connectivity $\rho$ that minimizes the time complexity for the majority of network settings. The same observation also applies to the memory complexity, and it turns out that these optimal segment sizes differ only minimally. When varying the size of the GHZ state of an objective, the optimal number of segments shifts towards smaller sizes. As a consequence, for a real network supporting GHZ state objectives of varying sizes, it will be a co-design heuristic decision to choose the best segment size. For instance, in the context of distributed quantum computing at data center scale, a quantum network operator can use our scaling analysis and workload characteristics to plan the segment size.

The time complexity for the gateway-based saga derivation shows a different behavior. For a balanced tree segmentation, increasing the number of segments decreases the time complexity, whereas the memory complexity shows a similar situation as the memory complexity in the graph-based saga derivation. Therefore, the chosen segment size for a network will correspond to a trade-off between keeping the time complexity low but at the same time attempting to minimize the memory complexity of the gateway-based saga derivation.

Comparing graph-based and gateway-based saga derivations yields interesting insights. At first glance it appears that the gateway-based saga derivation outperforms the graph-based saga derivation in the studied settings for both metrics (i.e., time and memory complexity). This is evident from the minimum time complexity of $10^3$ for gateway-based versus $10^6$ for graph-based saga derivation. When it comes to the memory complexity, the minimum for graph-based saga derivation is around $10^5$, whereas the gateway-based approach's minimum settles around $10^4$. However the quality of the identified saga will differ: Graph-based saga derivation uses global segment-knowledge whereas gateway-based saga derivation utilizes distributed, more localized, information information when computing a saga. As a consequence, it is expected that the graph-based saga derivation will find more optimal solution than the gateway-based saga derivation. We point out that this corresponds to a design choice. For example, for a datacenter-scale modular quantum computing architecture the graph-based saga derivation is favorable, as the network will corresponds to a single administrative domain. In contrast, for a quantum internet with multiple administrative domains the gateway-based saga derivation will be necessary.

%We point out that the gateway-based saga derivation, even though achieving better complexity results, will be more difficult to implement and operate in a real-world quantum network. The distributed manner of operating the network and its segments in the gateway-based saga derivation poses a challenge. In contrast, the graph-based approach provides a viable alternative with straightforward implementation and management. Furthermore, the derived saga for the gateway-based approach lacks global knowledge of the segmentation graph. Contrarily, for graph-based saga derivation a Steiner tree with minimal metric is computed. As a consequence, the saga performance of graph-based saga derivation will be superior to gateway-based saga derivation.

\section{Data Availability}
Data sharing is not applicable to this article as no datasets were generated or analysed during the current study.

\section{Acknowledgements}
This research was funded in whole or in part by the Austrian Science Fund (FWF) 10.55776/P36009, 10.55776/P36010, 10.55776/PAT1710825 and 10.55776/COE1. For open access purposes, the author has applied a CC BY public copyright license to any author accepted manuscript version arising from this submission. Finanziert von der Europ\"aischen Union - NextGenerationEU. This material is based upon work supported by the U.S. Department of Energy, Office of Science, Advanced Scientific Computing Research (ASCR) program under contract number DE-AC02-06CH11357 as part of the InterQnet quantum networking project. R.H., J.C., and R.K. acknowledge support from the Argonne National Laboratory Directed Research and Development (LDRD) program. 

\section{Author Contributions}

A.P and B.M developed the main concepts, ideas, designs and algorithms of this work, and contributed to the writing of the manuscript. I.K formulated the complexity analysis. R.J.H and A.K developed the numerical simulations and prepared the plots. J.C assisted on refining the mains concepts and contributed to writing of the manuscript. R.K supervised the project. All authors reviewed the manuscript.

\section{Competing Interests}

The authors have no competing interest to disclose.

\bibliographystyle{ieeetr}
\bibliography{bibliography}

% \section*{Government License}
% The submitted manuscript has been created by UChicago Argonne, LLC, Operator of Argonne National Laboratory (``Argonne''). Argonne, a U.S. Department of Energy Office of Science laboratory, is operated under Contract No. DE-AC02-06CH11357. The U.S. Government retains for itself, and others acting on its behalf, a paid-up nonexclusive, irrevocable worldwide license in said article to reproduce, prepare derivative works, distribute copies to the public, and perform publicly and display publicly, by or on behalf of the Government. The Department of Energy will provide public access to these results of federally sponsored research in accordance with the DOE Public Access Plan. \href{http://energy.gov/downloads/doe-public-access-plan}{http://energy.gov/downloads/doe-public-access-plan.}

\end{document}